\documentclass[11pt,a4paper]{article}
\usepackage[T1]{fontenc}
\usepackage[utf8]{inputenc}
\usepackage{lmodern}
\usepackage[margin=2.0cm]{geometry}
\usepackage{amsmath,amssymb}
\usepackage{graphicx}
\usepackage{booktabs}
\usepackage{multirow}
\usepackage{caption}
\usepackage{subcaption}
\usepackage{authblk}
\usepackage[hidelinks]{hyperref}
\usepackage{url}

\graphicspath{{figures/}}

\title{Steganography and Steganalysis of Multispectral Satellite Imagery: Statistical Distortion and Blind Detection of LSB Embedding in Sentinel-2 Level-2A Imagery}

\author[1]{Martyna Durda}
\author[1,2]{Amit Kumar Mishra}
\author[1]{Michał Lupa}
\affil[1]{Faculty of Space Technologies, AGH University of Krakow, Krak\'ow, Poland}
\affil[2]{University West, Trollh\"attan, Sweden}
\date{}

\begin{document}
\maketitle

\begin{abstract}
Sentinel-2 Level-2A imagery is stored as integer digital numbers (DNs) that encode surface reflectance, so hidden information embedded in the samples also alters statistics used in scientific analysis. This paper presents a proof of concept linking steganographic embedding, statistical distortion and image-only detection. Least significant bit replacement (LSBR) was applied to 65 patches of forest, sea and urban cover (four 10\,m bands, five acquisitions) at payloads of 0.05--1.00 bits per sample. All 325 stego images were verified, with 8,093,537 message bits recovered without error. In an overlap-audited 60-patch subset, histogram total variation increased from 0.0137 to 0.1496 with payload. B08 and urban patches showed the largest global histogram changes, whereas sea patches showed the largest local spatial-residual changes, so global distribution distances alone do not characterise the changes relevant to spatial steganalysis. For detection without the original, a compact 240-feature representation based on histograms of clipped first-order directional differences was combined with regularised logistic regression. It outperformed the tested parity, mutual-information and residual co-occurrence features in acquisition-grouped validation, with similar results for LSBR and LSB matching (development ROC-AUC 0.940 at 0.50 bits per sample). On 27 observations from nine geographically separate sites, frozen detectors retained high discrimination (AUC 0.931 and 0.933), but the unchanged threshold produced an 11.1\% false-positive rate, concentrated in forest covers from a single acquisition, consistent with cover-source mismatch. Ranking ability therefore transfers, while reliable fixed-threshold classification is not established.
\end{abstract}


\section{Introduction}

Sentinel-2 provides multispectral imagery for environmental monitoring, land-cover analysis and change detection~\cite{drusch2012,esa_psd}. Its images are stored as integer arrays, which can also carry hidden information. Steganography hides information in a carrier so that its presence is not apparent; steganalysis detects such hidden information. Statistical steganalysis looks for changes in the distribution of image samples and in the relations between neighbouring samples~\cite{cachin1998,fridrich2009}.

In Sentinel-2 Level-2A products, the stored DNs are linked to surface reflectance through product metadata~\cite{esa_l2a}. Because the bands are physical measurements, embedding changes statistics used in scientific analysis. This paper therefore studies embedding and detection together: how embedding changes the statistics of an image, and whether the change can be detected without the original.

Least significant bit replacement (LSBR) and least significant bit matching (LSBM) change a selected sample by at most one DN. They are simple and well-defined baselines, and statistics of neighbouring samples are known to reveal such changes~\cite{pevny2010,fridrich2012}. However, a detector trained on one image source can behave differently on another, a problem known as cover-source mismatch~\cite{lubenko2012,ker2014}. For satellite imagery, acquisitions differ in location, date and processing. The detector is therefore evaluated here both on its discrimination and on its false-positive rate for acquisitions not used in training.

The paired comparison of original and modified images addresses two hypotheses:
\begin{itemize}
  \item \textbf{H1:} Increasing payload produces greater statistical distortion.
  \item \textbf{H2:} Statistical distortion varies with spectral band and land cover.
\end{itemize}
The detection experiments address three research questions:
\begin{itemize}
  \item \textbf{RQ1:} Can local statistical descriptors distinguish modified from unmodified patches without the original?
  \item \textbf{RQ2:} How do discrimination and false alarms vary with embedding method, payload, land cover and acquisition?
  \item \textbf{RQ3:} Does the selected detector transfer to geographically separate imagery?
\end{itemize}

The paper makes four contributions. First, a reproducible experimental framework is developed for information embedding and statistical analysis that operates directly on the stored DNs of four Sentinel-2 Level-2A bands and integrates patch preparation, baseline characterisation, controlled embedding and extraction verification. Second, the statistical effects of LSBR are quantified with respect to payload, spectral band and land cover. A principal finding is that global DN-histogram distortion and local spatial-residual distortion exhibit opposite land-cover orderings: urban patches have the largest global histogram changes, whereas sea patches have the largest residual changes. Third, a compact image-only steganalysis approach based on directional histograms of first-order spatial residuals is evaluated against parity, spatial mutual-information and residual co-occurrence representations, for both LSBR and LSBM. The contribution is the evaluation of a compact representation on multispectral satellite data, rather than a new embedding algorithm or residual model. Fourth, detector transferability is assessed through acquisition-grouped validation and external evaluation on geographically separate imagery, separating threshold-independent discrimination from classification at an unchanged decision threshold.

The remainder of the paper is organised as follows. Section~\ref{sec:related} reviews related work. Section~\ref{sec:methods} describes the data and the two experimental designs. Section~\ref{sec:results} presents the results, Section~\ref{sec:discussion} discusses them, and Section~\ref{sec:conclusion} concludes.

\section{Related Work}\label{sec:related}

\paragraph{Security, payload and distortion.}
Cachin relates steganographic security to the divergence between cover and stego distributions~\cite{cachin1998}. Fridrich and the surveys by Hussain et al.\ and Kadhim et al.\ describe the trade-off between payload, distortion and detectability~\cite{fridrich2009,hussain2018,kadhim2019}. Mean squared error (MSE) and peak signal-to-noise ratio (PSNR) measure numerical distortion; neither establishes statistical security. Total variation (TV) measures changes in histogram probability mass, while Jensen--Shannon divergence provides a symmetric, bounded measure of distribution difference. Both are used here for paired comparisons; they do not measure what an observer without the original can detect. The square-root law shows that, under certain assumptions, capacity at controlled detectability grows with the square root of cover size~\cite{ker2008sqrt}. It does not establish a safe payload for Sentinel-2, and a change of one DN or a high PSNR alone is not evidence of security.

\paragraph{LSB replacement and LSB matching.}
LSBR replaces the least significant bit of a sample with a message bit. It is simple to implement and extract, and each change is at most one DN. Its weakness is the predictable effect on even--odd histogram pairs~\cite{hussain2018,kadhim2019}. LSBM increases or decreases a sample by one when its parity differs from the message bit. It avoids the replacement-specific pattern but still changes local statistics; Ker showed that LSBM can be detected using histogram characteristic functions and adjacency information~\cite{ker2005lsbm}. Adaptive methods instead assign a cost to sample changes, for example through syndrome-trellis coding~\cite{filler2011} or UNIWARD~\cite{holub2014}. Uniform embedding is used here to isolate the effects of payload, spectral band and image source; adaptive embedding remains an extension.

\paragraph{Targeted and blind steganalysis.}
RS analysis detects changes in groups of pixels caused by LSB flipping~\cite{fridrich2001rs}, and sample-pair analysis uses relations between pairs of values to detect embedding and estimate payload~\cite{dumitrescu2003}; Ker connects these methods through a general structural framework~\cite{ker2005framework}. These detectors are interpretable but replacement-specific. A blind detector receives only the image being examined, although it can be trained on labelled cover and stego examples~\cite{fridrich2009}. Here, \emph{blind} means that the original is not required at prediction time, not that the embedding method or payload is unknown during training. Pevn\'y, Bas and Fridrich developed SPAM, which models dependencies between neighbouring pixel differences using Markov transitions~\cite{pevny2010}; Fridrich and Kodovsk\'y extended this principle in spatial rich models~\cite{fridrich2012}. Larger models need more training data and computation, so this study evaluates a compact representation rather than reproducing the full SPAM or rich-model feature spaces.

\paragraph{Remote-sensing imagery as a cover source.}
Level-2A supplies atmospherically corrected surface reflectance encoded as integer DNs~\cite{esa_psd,esa_l2a}. Since processing baseline 04.00, stored DNs include a band-dependent \texttt{BOA\_ADD\_OFFSET}, and DN zero is reserved for no-data. The lowest bit of a DN is therefore not a separate physical measurement. Natural statistics differ between bands, land covers, acquisition dates and processing conditions, and a detector may mistake these differences for embedding artefacts. Luo et al.\ use deep information hiding for remote-sensing image distribution in compressed RGB representations~\cite{luo2024}, and Wu, Hu and Liu study payload allocation across multiple remote-sensing carriers~\cite{wu2024}. Neither directly evaluates single-bit changes in stored Level-2A DNs.

\paragraph{Source mismatch and evaluation design.}
Lubenko and Ker showed that detection accuracy can fall when training and test covers come from different sources~\cite{lubenko2012}; Ker and Pevn\'y discuss model mismatch and ways to report detection performance~\cite{ker2014}. Roberts et al.\ recommend grouped validation for structured spatial and temporal data~\cite{roberts2017}. Patches from one acquisition share geography and processing conditions, so random splits can inflate performance estimates. Under cover-source mismatch, a detector may retain its ability to rank cover and stego images while producing more false alarms on a different source, so discrimination must be distinguished from classification at a fixed threshold.

Together, these strands do not directly establish the combined behaviour of embedding, carrier-dependent distortion, image-only detection and geographic transfer in Sentinel-2 Level-2A imagery. This paper addresses that gap within a proof-of-concept scope; it does not claim a new embedding algorithm, superiority over established steganalysis methods, or operational reliability.

\section{Data and Methods}\label{sec:methods}

\subsection{Research Design}
The study needs two kinds of evidence. H1 and H2 concern the size of the change and are tested on pairs of original and stego patches, so that differences can be attributed to embedding when the original is known exactly. RQ1--RQ3 concern detection from a single patch and are tested with a classifier, including on scenes not used for development. Table~\ref{tab:design} links each question to its experiment, data and figures of merit. All detection design choices are made on development data and frozen before external scoring, validation holds out whole acquisitions, and the external tile is spatially separate from all development tiles.

\begin{table}[htbp]
\centering
\caption{Study design: hypotheses and research questions, experiments and figures of merit.}
\label{tab:design}
\small
\begin{tabular}{p{1.8cm}p{6.6cm}p{5.4cm}}
\toprule
Question & Experiment and data & Figures of merit \\
\midrule
H1, H2 & Paired comparison: all 65 patches, LSBR, five rates, random positions & Distortion, TV/JS/KS, $\Delta F$, rank tests \\
RQ1, RQ2 & Detector development: 60-patch subset, LSBR and LSBM, 5 rates $\times$ 5 seeds, acquisition-grouped validation & ROC-AUC, TPR, FPR, BA by method, payload, land cover and acquisition \\
RQ3 & External evaluation: 27 patches, nine new sites, frozen detectors & Same, plus $P_E$, TPR at FPR ceilings, date bootstrap \\
\bottomrule
\end{tabular}
\end{table}

\subsection{Sentinel-2 Data and Patches}
The data are Sentinel-2 Level-2A products from the Copernicus Programme, bands B02, B03, B04 and B08 at 10\,m resolution~\cite{esa_psd}. These products are distributed freely, stored as 16-bit integers, and the four bands share a resolution, so no resampling is needed within a patch. Five Sentinel-2A acquisitions from July to October 2026 were used for development (Table~\ref{tab:dataset}).

\begin{table}[htbp]
\centering
\caption{Development dataset by acquisition and land cover (number of patches).}
\label{tab:dataset}
\small
\begin{tabular}{lllrrr}
\toprule
Acquisition date & Tile & Baseline & Forest & Sea & Urban \\
\midrule
29.07.2026 & T34UDA & N0512 & 6 & 0 & 0 \\
17.08.2026 & T36TYR & N0512 & 4 & 16 & 2 \\
24.08.2026 & T32TQM & N0512 & 5 & 5 & 8 \\
01.09.2026 & T30TVK & N0512 & 0 & 0 & 5 \\
13.10.2026 & T36SXA & N0513 & 1 & 5 & 8 \\
\midrule
Total & & & 16 & 26 & 23 \\
\bottomrule
\end{tabular}
\end{table}

\begin{figure}[htbp]
\centering
\begin{subfigure}{0.18\textwidth}\centering\includegraphics[width=\linewidth]{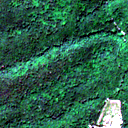}\caption{Forest}\end{subfigure}\hspace{0.03\textwidth}
\begin{subfigure}{0.18\textwidth}\centering\includegraphics[width=\linewidth]{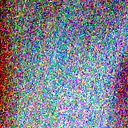}\caption{Sea}\end{subfigure}\hspace{0.03\textwidth}
\begin{subfigure}{0.18\textwidth}\centering\includegraphics[width=\linewidth]{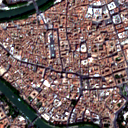}\caption{Urban}\end{subfigure}
\caption{Examples of the three land-cover classes, tile T32TQM, 24 August 2026. RGB previews (B04, B03, B02) for display only. Contains modified Copernicus Sentinel data (2026).}
\label{fig:patches}
\end{figure}

Forest, sea and urban patches were selected interactively from true- and false-colour composites, with supporting spectral indices and visual review of the labels. Each patch has $128\times128$ pixels in four bands (about 1.64\,km$^2$) and was saved as a NumPy array and a GeoTIFF. Figure~\ref{fig:patches} shows an example of each class. Three sets were used: (i) the paired embedding study, all 65 patches; (ii) detector development, a 60-patch subset (15 forest, 25 sea, 20 urban) remaining after a spatial-overlap audit; and (iii) external evaluation, 27 observations of nine new sites (Section~\ref{sec:external}).

Embedding changes stored values, not physical quantities, so the analysis is carried out on the unsigned 16-bit DNs. Surface reflectance is obtained from the DN as~\cite{esa_l2a}
\begin{equation}
\rho_{\mathrm{BOA}} = \frac{\mathrm{DN} + \texttt{BOA\_ADD\_OFFSET}}{\texttt{BOA\_QUANTIFICATION\_VALUE}}.
\label{eq:refl}
\end{equation}
DN $=0$ is no-data. In the paired study, only samples with DN $\geq 2$ were eligible for embedding; the patches contained no zeros and one sample with DN $=1$.

\subsection{Baseline Characterisation}
LSBR acts on even--odd DN pairs, so the shape of the original histogram limits how much change a given payload can produce, and the detectability of a change depends on the local dependencies already present. For each patch and band we computed descriptive statistics, DN Shannon entropy
\begin{equation}
H(X) = -\sum_i p_i \log_2 p_i,
\end{equation}
where $p_i$ is the proportion of valid samples in DN bin $i$; the fraction of LSB values equal to one; binary LSB entropy; entropy of overlapping $2\times2$ LSB patterns; DN modulo-four frequencies; horizontal and vertical correlation; LSB agreement of adjacent pixels; and the six interband correlations. Local DN standard deviation in $16\times16$ blocks describes texture.

\subsection{Embedding}
LSBR replaces the least significant bit of a selected sample with a message bit $m$,
\begin{equation}
x' = x - (x \bmod 2) + m,
\label{eq:lsbr}
\end{equation}
so a sample changes by at most one DN. Payload rates were $r\in\{0.05, 0.10, 0.25, 0.50, 1.00\}$ bits per eligible sample, with $N_{\mathrm{payload}}=\lfloor r N_{\mathrm{eligible}}\rfloor$ bits per band; for a full $128\times128$ band this is 819, 1,638, 4,096, 8,192 and 16,384 bits. Positions were drawn uniformly without replacement within each band, and message bits were random and equiprobable. A master seed was used and a separate seed for each patch, rate and band was derived with SHA-256, so that every stego image can be regenerated. Every patch was embedded at all five rates, giving 325 four-band stego images and 1,300 band-level records. Message bits were then extracted and compared with the generated payload, and the checks confirmed that only selected positions changed and that no change exceeded one DN.

For detector development, LSBM was added because it does not produce the replacement-specific even--odd pattern. LSBM leaves a sample unchanged when its parity matches the message bit and otherwise changes it by $u\in\{-1,+1\}$ drawn with equal probability:
\begin{equation}
x' = \begin{cases} x, & x \bmod 2 = m,\\ x+u, & x \bmod 2 \neq m.\end{cases}
\label{eq:lsbm}
\end{equation}
In the detection data, positions were drawn from the whole band, $k=\lfloor rN + 10^{-9}\rfloor$ with $N=16{,}384$, without a DN eligibility mask, for five seeds $s\in\{11,29,47,73,101\}$. The same positions and message bits were used for LSBR and LSBM; LSBM directions were drawn separately.

\subsection{Original-versus-Stego Comparison}
The proportion of modified samples, MAE and RMSE were computed per band, and PSNR used the 16-bit range, $\mathrm{PSNR}=10\log_{10}(65535^2/\mathrm{MSE})$. For normalised DN histograms $P$ and $Q$ (one bin per DN value),
\begin{equation}
TV(P,Q)=\tfrac12\sum_i |P_i-Q_i|,\qquad
JS(P,Q)=\tfrac12 D_{\mathrm{KL}}(P\|M)+\tfrac12 D_{\mathrm{KL}}(Q\|M),\quad M=\tfrac{P+Q}{2},
\end{equation}
with base-2 logarithms; the Kolmogorov--Smirnov (KS) distance was also computed. Changes in the baseline descriptors were computed as $\Delta F = F_{\mathrm{stego}}-F_{\mathrm{original}}$.

\paragraph{Expected histogram change.}
For LSBR with equiprobable bits, the expected stego histogram follows from the original even--odd pairs $(2k, 2k+1)$ with normalised frequencies $h_{2k}$ and $h_{2k+1}$:
\begin{equation}
E[h'_{2k}] = \left(1-\tfrac{r}{2}\right)h_{2k}+\tfrac{r}{2}h_{2k+1},\qquad
E[h'_{2k+1}] = \tfrac{r}{2}h_{2k}+\left(1-\tfrac{r}{2}\right)h_{2k+1}.
\end{equation}
The TV between the original and expected stego histogram is then
\begin{equation}
TV\!\left(h, E[h']\right)=\frac{r}{2}\,I_{\mathrm{pair}},\qquad I_{\mathrm{pair}}=\sum_k |h_{2k}-h_{2k+1}|,
\label{eq:ipair}
\end{equation}
where the sum is over eligible pairs. This quantity can be computed from the original histogram alone; it is the TV of the expected histogram, not the expectation of the observed TV.

\paragraph{Statistical testing.}
Patches are the unit of analysis. Differences in histogram TV between land covers were tested at each rate with Kruskal--Wallis tests (Holm-adjusted) and effect size $\varepsilon^2$, followed by pairwise Mann--Whitney tests. Because patches are clustered in five acquisitions, a permutation test within the acquisitions that contain all three classes (30,000 permutations) checked that the ordering was not caused by acquisition alone. Paired changes in descriptors at full payload were tested with the Wilcoxon signed-rank test with Holm adjustment. The tests are descriptive for this dataset. To express the change on a physical scale, the paired change in NDVI was computed with the Level-2A offset applied, using only pixels with positive offset-corrected reflectance and a combined corrected DN of at least 200.

\subsection{Detection}
A cover patch is an unmodified patch ($y=0$) and a stego patch contains an embedded random message ($y=1$); only features computed from the patch itself are allowed.

\paragraph{Features.}
Embedding adds noise-like changes, whereas neighbouring pixels in natural imagery are strongly correlated, so features based on differences between neighbouring pixels suppress scene content and emphasise the disturbance~\cite{pevny2010}. Four families were compared: a 28-feature LSB/parity baseline, 16 spatial-dependency (mutual-information) scores, histograms of clipped directional DN differences, and co-occurrences of neighbouring differences. For band $b$ and displacement $\delta\in\{(0,1),(1,0),(1,1),(1,-1)\}$,
\begin{align}
D_{b,\delta}(i,j) &= X_b(i+\delta_r, j+\delta_c) - X_b(i,j),\\
R_{b,\delta,T}(i,j) &= \max\!\left(-T, \min\!\left(T, D_{b,\delta}(i,j)\right)\right).
\end{align}
Each residual is binned into $2T+1$ values; for $T=7$ there are $15\times4\times4=240$ features. This family follows the spatial-residual idea of SPAM but uses marginal first-order histograms and omits transition dependencies. The co-occurrence family has 3,600 features and the full set 3,884.

\paragraph{Classifier and validation.}
Each condition (2 methods $\times$ 5 rates $\times$ 5 seeds $=50$) has its own classifier: a standard scaler followed by logistic regression ($C=0.1$, liblinear, balanced class weights). A patch is classified as stego when the stego probability is at least 0.5. Development used five folds, each holding out one acquisition and its stego versions (6, 20, 16, 5 and 13 covers); scaling and coefficients were fitted on the training folds only. The clipping bound $T\in\{2,4,7\}$ was chosen by pooled out-of-fold ROC-AUC at $r=0.10$, averaged over seeds and methods, preferring the smaller bound when means differed by 0.01 or less; per-acquisition AUC was used as a check. Both gave $T=7$. After selection, one model per condition was refitted on all development data and frozen.

\paragraph{External evaluation.}\label{sec:external}
The external set has 27 patches from tile T34UCF, acquired on 1 May, 25 June and 28 September 2026: nine sites (three forest, three sea, three urban), each observed three times. For every patch, one cover and 50 stego feature rows were generated with the frozen embedding code (source checksum verified). The 50 frozen pipelines scored the external covers and stegos with no refitting, recalibration or threshold change. A footprint audit against the earlier source tiles, using MGRS envelopes with a 20\,km margin, found no overlap; the minimum separation was about 397\,km.

\paragraph{Metrics.}
ROC-AUC measures separability independently of any threshold. At the fixed 0.5 cutoff, with stego as the positive class,
\begin{equation}
\mathrm{TPR}=\frac{TP}{TP+FN},\quad \mathrm{FPR}=\frac{FP}{FP+TN},\quad \mathrm{BA}=\tfrac12\left(\mathrm{TPR}+1-\mathrm{FPR}\right).
\end{equation}
Metrics were computed per seed and averaged. Development AUC used pooled out-of-fold predictions. External uncertainty was described with an acquisition-date bootstrap (5,000 replicates) that resamples whole dates. The minimum equal-prior error $P_E=\tfrac12\min_\tau\{\mathrm{FPR}(\tau)+1-\mathrm{TPR}(\tau)\}$ and the TPR at FPR ceilings of 1\% and 5\% were computed from the stored scores~\cite{ker2014}. The workflow was implemented in Python with NumPy, pandas, SciPy, Rasterio, Matplotlib and scikit-learn.

\section{Results}\label{sec:results}

\subsection{Embedding Verification and Baseline Statistics}
The overlap audit removed five patches (333--3,692 overlapping pixels, 2.03\%--22.53\% of a patch), leaving 15 forest, 25 sea and 20 urban patches. At 1.00 bits per sample, a fully eligible four-band patch holds 65,536 bits (8,192 bytes). All 1,300 band-level records passed verification, and a readback of the saved arrays recovered 8,093,537 bits with zero mismatches. Successful extraction alone does not establish steganographic security.

\begin{figure}[htbp]
\centering
\includegraphics[width=0.8\textwidth]{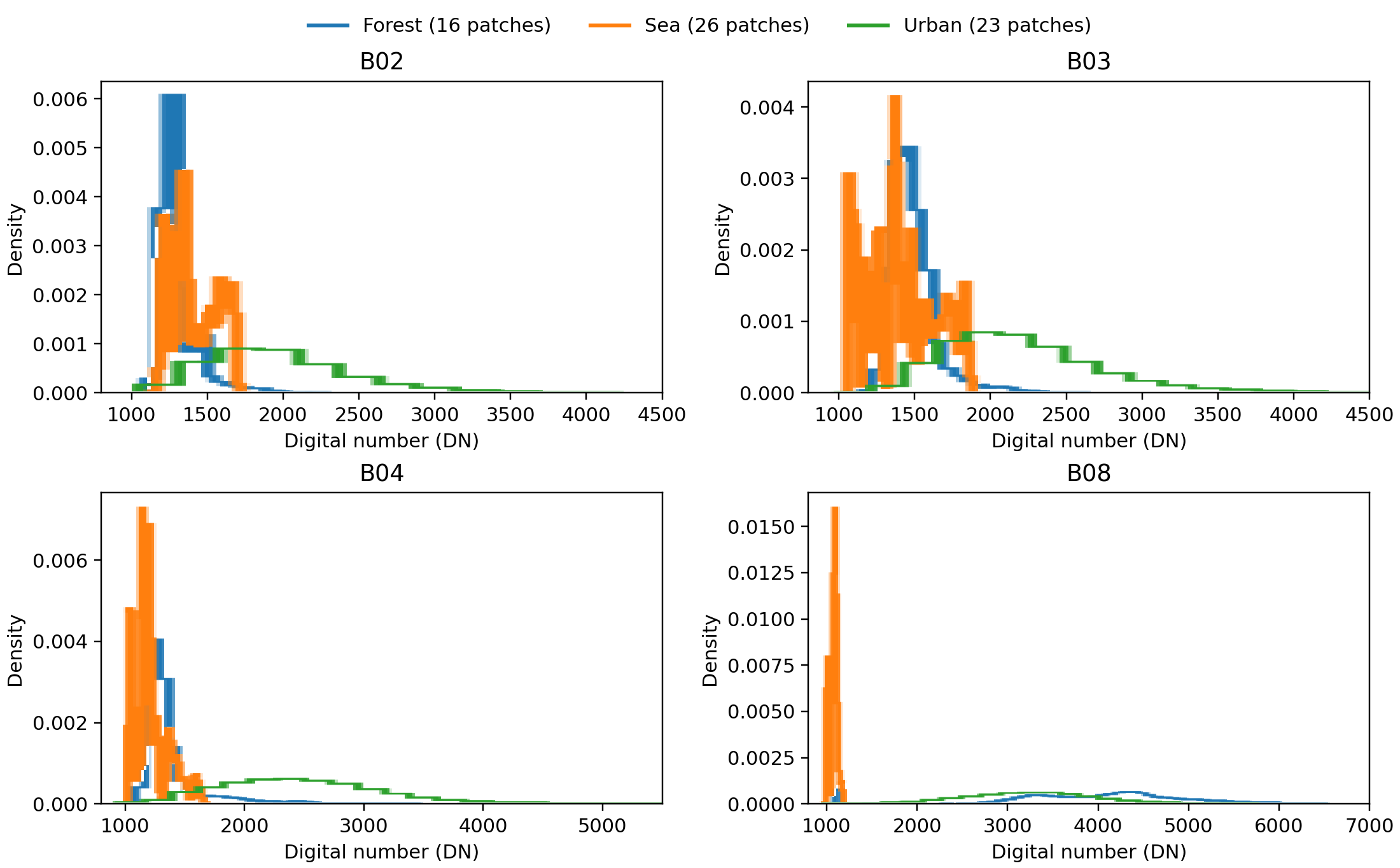}
\caption{Original DN distributions by band and land cover for all 65 patches (16 forest, 26 sea, 23 urban); tails outside the shown ranges are omitted.}
\label{fig:dnhist}
\end{figure}

Table~\ref{tab:entropy} gives DN entropy by band and land cover. Urban patches have the highest entropy in all four bands and sea the lowest. Forest B08 holds on average about 1,837 distinct DN values, forest B02 about 540 and sea B08 about 74. Mean LSB-one fractions were close to 0.5 in all groups. Figure~\ref{fig:dnhist} shows the DN distributions of all 65 patches: urban patches exhibit greater DN diversity, whereas sea patches generally have narrower distributions. The selected images are therefore not a statistically homogeneous carrier source.

\begin{table}[htbp]
\centering
\caption{Original DN Shannon entropy by band on the 60-patch subset, mean $\pm$ population SD (bits).}
\label{tab:entropy}
\small
\begin{tabular}{lccc}
\toprule
Band & Forest ($n=15$) & Sea ($n=25$) & Urban ($n=20$) \\
\midrule
B02 & $7.461\pm0.752$ & $6.147\pm0.542$ & $10.543\pm0.222$ \\
B03 & $8.075\pm0.746$ & $6.031\pm0.764$ & $10.627\pm0.219$ \\
B04 & $7.786\pm0.988$ & $5.625\pm0.847$ & $10.917\pm0.182$ \\
B08 & $9.896\pm1.409$ & $5.066\pm0.410$ & $10.740\pm0.320$ \\
\bottomrule
\end{tabular}
\end{table}

\subsection{Payload and Statistical Distortion (H1)}
For unbiased message bits, half of the selected samples are expected to change. The observed modified fractions over the 65 patches were 0.0250, 0.0500, 0.1250, 0.2503 and 0.5004 for $r=0.05$ to $1.00$, matching $r/2$. Each change has a magnitude of one DN, so MAE and MSE equal the modified fraction. At full payload the mean JS divergence was 0.0510 bits, the mean KS distance 0.00691 and the mean PSNR 99.34\,dB.

\begin{figure}[htbp]
\centering
\includegraphics[width=0.82\textwidth]{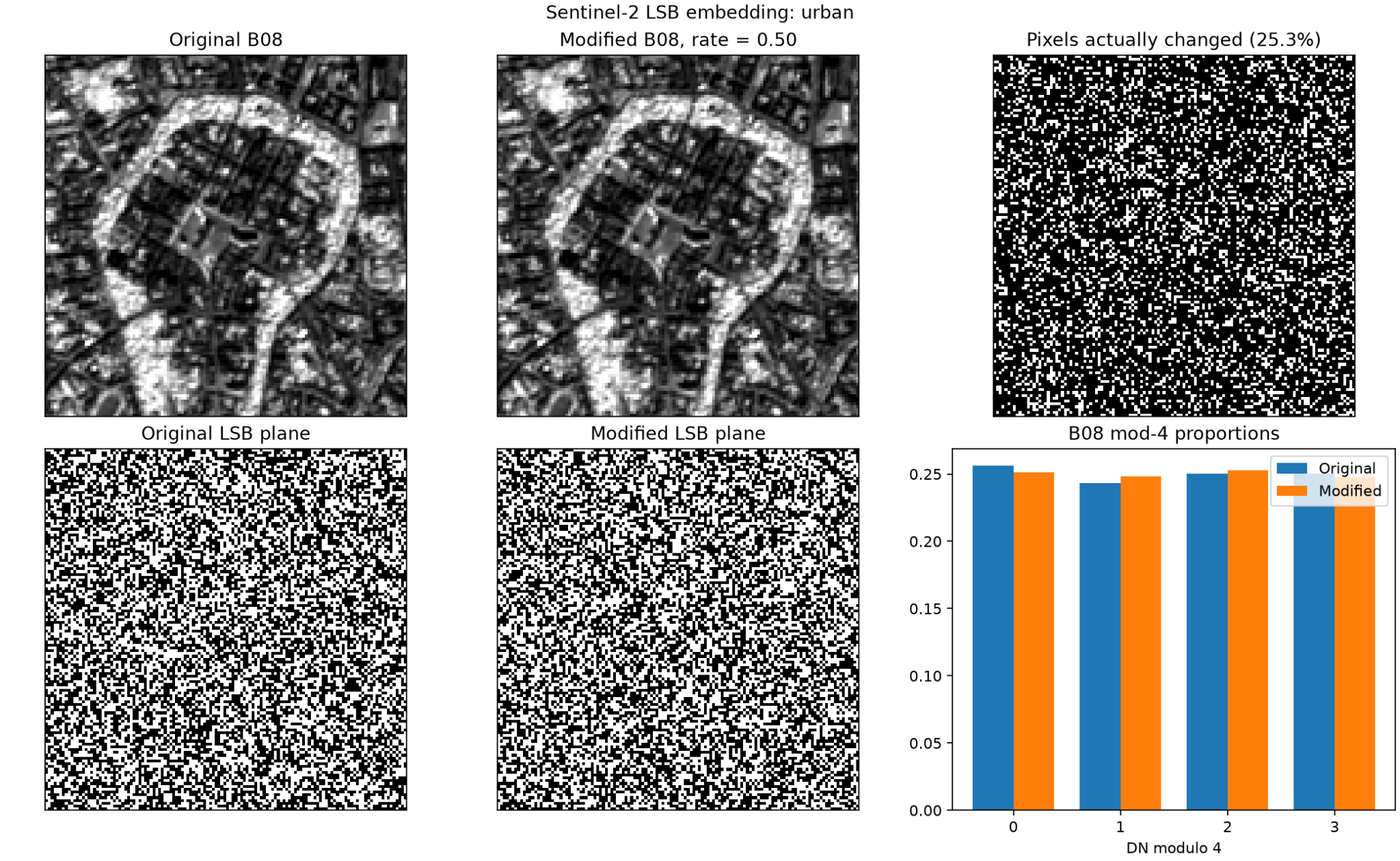}
\caption{Urban B08 example at 0.50 bits/sample: original and modified band, changed-sample mask, LSB planes and modulo-four proportions. Contains modified Copernicus Sentinel data (2026).}
\label{fig:urban}
\end{figure}

Histogram TV and DN entropy rose monotonically with payload (Table~\ref{tab:tv}). Restricting the analysis to the 60 overlap-audited patches changed mean TV negligibly relative to all 65 patches (0.1496 versus about 0.152 at full payload). Figure~\ref{fig:urban} shows an urban B08 patch at 0.50 bits per sample: 25.3\% of samples changed, yet the original and modified bands are visually indistinguishable. Paired Wilcoxon tests at full payload showed that DN entropy increased in all 60 patches (mean $+0.1122$ bits, $p\approx1.6\times10^{-11}$). LSB imbalance (mean $-0.0064$) and horizontal LSB agreement decreased (Holm-adjusted $p\approx5.9\times10^{-5}$ and $8.8\times10^{-5}$), and the entropy of $2\times2$ LSB patterns rose by about 0.0054 bits ($p\approx2.3\times10^{-4}$). These results support H1: although each modification is limited to one DN, the cumulative effect is measurable.

\begin{table}[htbp]
\centering
\caption{Original--stego histogram TV (mean $\pm$ patch-level SD) and DN entropy change by payload, 60-patch subset; TV is also given by land cover.}
\label{tab:tv}
\small
\begin{tabular}{cccccc}
\toprule
Rate & TV all (60) & TV forest (15) & TV sea (25) & TV urban (20) & $\Delta$DN entropy (bits) \\
\midrule
0.05 & $0.0137\pm0.0058$ & $0.0133\pm0.0026$ & $0.0081\pm0.0012$ & $0.0210\pm0.0008$ & $+0.0143$ \\
0.10 & $0.0237\pm0.0106$ & $0.0224\pm0.0047$ & $0.0138\pm0.0026$ & $0.0371\pm0.0016$ & $+0.0262$ \\
0.25 & $0.0485\pm0.0208$ & $0.0447\pm0.0114$ & $0.0305\pm0.0085$ & $0.0740\pm0.0051$ & $+0.0557$ \\
0.50 & $0.0843\pm0.0347$ & $0.0767\pm0.0226$ & $0.0565\pm0.0176$ & $0.1249\pm0.0130$ & $+0.0882$ \\
1.00 & $0.1496\pm0.0579$ & $0.1346\pm0.0464$ & $0.1095\pm0.0366$ & $0.2108\pm0.0299$ & $+0.1122$ \\
\bottomrule
\end{tabular}
\end{table}

\subsection{Influence of Land Cover and Spectral Band (H2)}

\begin{figure}[htbp]
\centering
\includegraphics[width=0.62\textwidth]{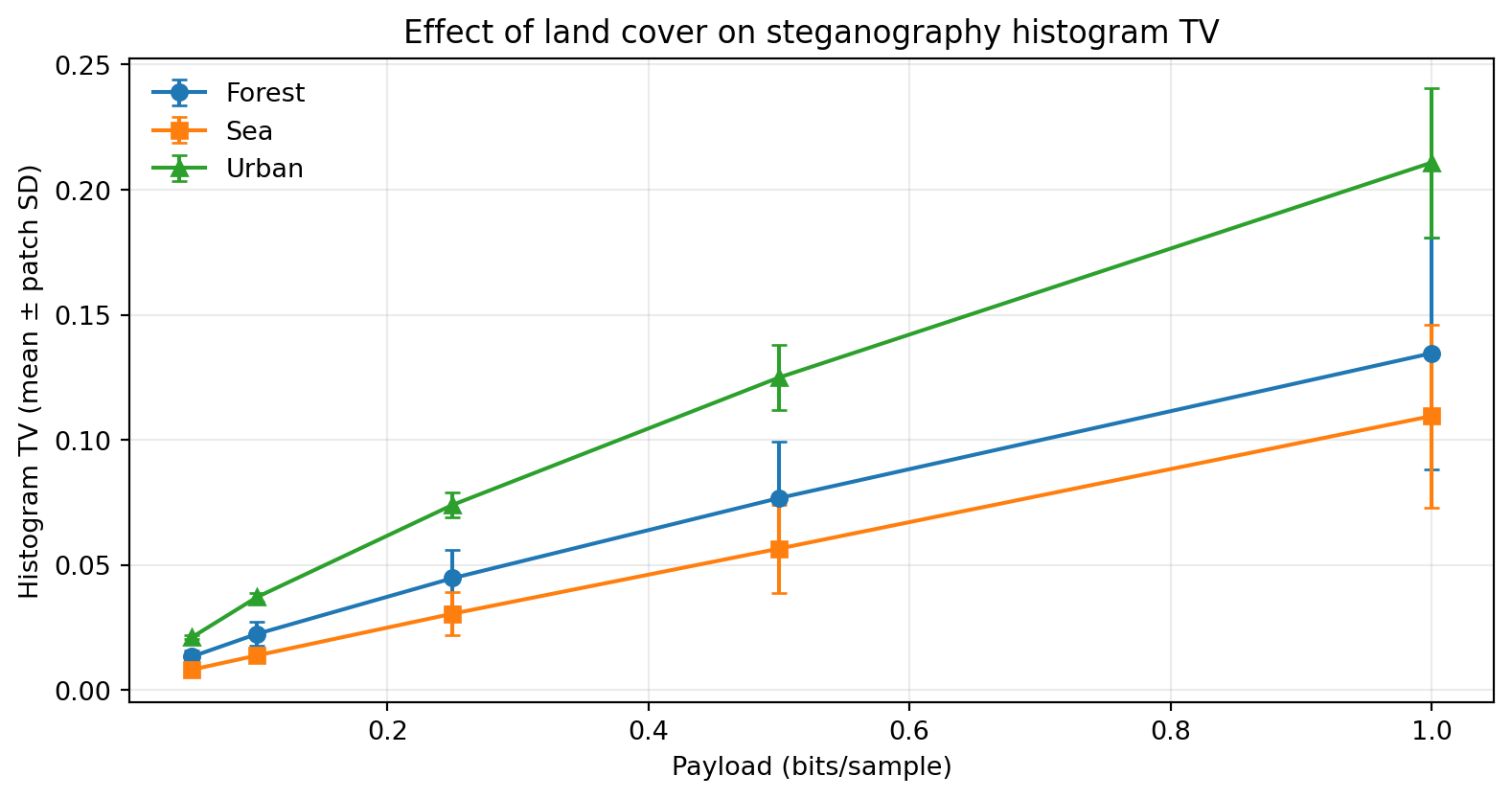}
\caption{Effect of land cover on original--stego histogram TV (mean $\pm$ patch SD), 60-patch subset.}
\label{fig:lctv}
\end{figure}

\paragraph{Land cover.}
Urban patches had the highest histogram TV at every rate and sea patches the lowest (Table~\ref{tab:tv}, Figure~\ref{fig:lctv}). Kruskal--Wallis tests at each rate separated the three classes ($H=32.6$--$49.2$, $p\leq8.6\times10^{-8}$, $\varepsilon^2=0.54$--$0.83$). At 1.00 bits per sample, post-hoc Mann--Whitney tests separated urban from forest ($p\approx0.00024$) and urban from sea ($p<0.00001$); forest and sea were not separated ($p\approx0.111$). The ordering sea $<$ forest $<$ urban also holds within acquisition T32TQM, and a permutation test within the three acquisitions that contain all classes (49 patches, 30,000 permutations) gave $p<0.000034$ at both 0.05 and 1.00 bits per sample. Patches are clustered in five acquisitions, so the $p$-values describe these data only.

\paragraph{Spectral band.}
B08 (near-infrared) showed the largest histogram and entropy changes, mainly in forest and urban patches (Table~\ref{tab:band}). Averaged over the audited patches, B08 histogram TV exceeded the B02--B04 mean by 0.0920 and its entropy shift by 0.1938 bits (both $p<10^{-6}$).

\begin{table}[htbp]
\centering
\caption{Full-payload histogram TV and DN entropy shift by band and land cover, 60 patches, means.}
\label{tab:band}
\small
\begin{tabular}{lcccccc}
\toprule
& \multicolumn{2}{c}{Forest} & \multicolumn{2}{c}{Sea} & \multicolumn{2}{c}{Urban} \\
\cmidrule(lr){2-3}\cmidrule(lr){4-5}\cmidrule(lr){6-7}
Band & TV & $\Delta H$ & TV & $\Delta H$ & TV & $\Delta H$ \\
\midrule
B02 & 0.0679 & $+0.0082$ & 0.1131 & $+0.0762$ & 0.1717 & $+0.0650$ \\
B03 & 0.0887 & $+0.0165$ & 0.1117 & $+0.0748$ & 0.1841 & $+0.0928$ \\
B04 & 0.0810 & $+0.0125$ & 0.0973 & $+0.0626$ & 0.2025 & $+0.1215$ \\
B08 & 0.3010 & $+0.4193$ & 0.1160 & $+0.0957$ & 0.2851 & $+0.3387$ \\
\bottomrule
\end{tabular}
\end{table}

\paragraph{Even--odd pair imbalance.}
Equation~\eqref{eq:ipair} predicts the TV between the original and the expected stego histogram from $I_{\mathrm{pair}}$ alone. For B08 at full payload the predicted TV was 0.282 (forest), 0.114 (sea) and 0.261 (urban), against observed values of 0.301, 0.116 and 0.285. The prediction reproduces the observed ordering, with sea lowest, and underestimates the observed TV by 2\%--9\%, as expected because it is the TV of the expected histogram rather than the expectation of the observed TV. The comparison uses reconstructed covers that matched 99.94\% of the original DN samples (4,257,183 of 4,259,840), so it is approximate.

\paragraph{Reflectance scale.}
A one-DN change corresponds to 0.0001 in reflectance (quantification value 10,000). The mean absolute NDVI change at full payload was 0.00038 (forest), 0.00024 (urban) and 0.00256 (sea; about 76\% of sea pixels retained by the reflectance mask), and it increased with payload (sea: 0.00016 at 0.05 bits per sample). NDVI was computed from the same reconstructed covers, so these are estimates.

\subsection{Residual Changes and Feature Selection (RQ1)}
\begin{figure}[htbp]
\centering
\includegraphics[width=0.62\textwidth]{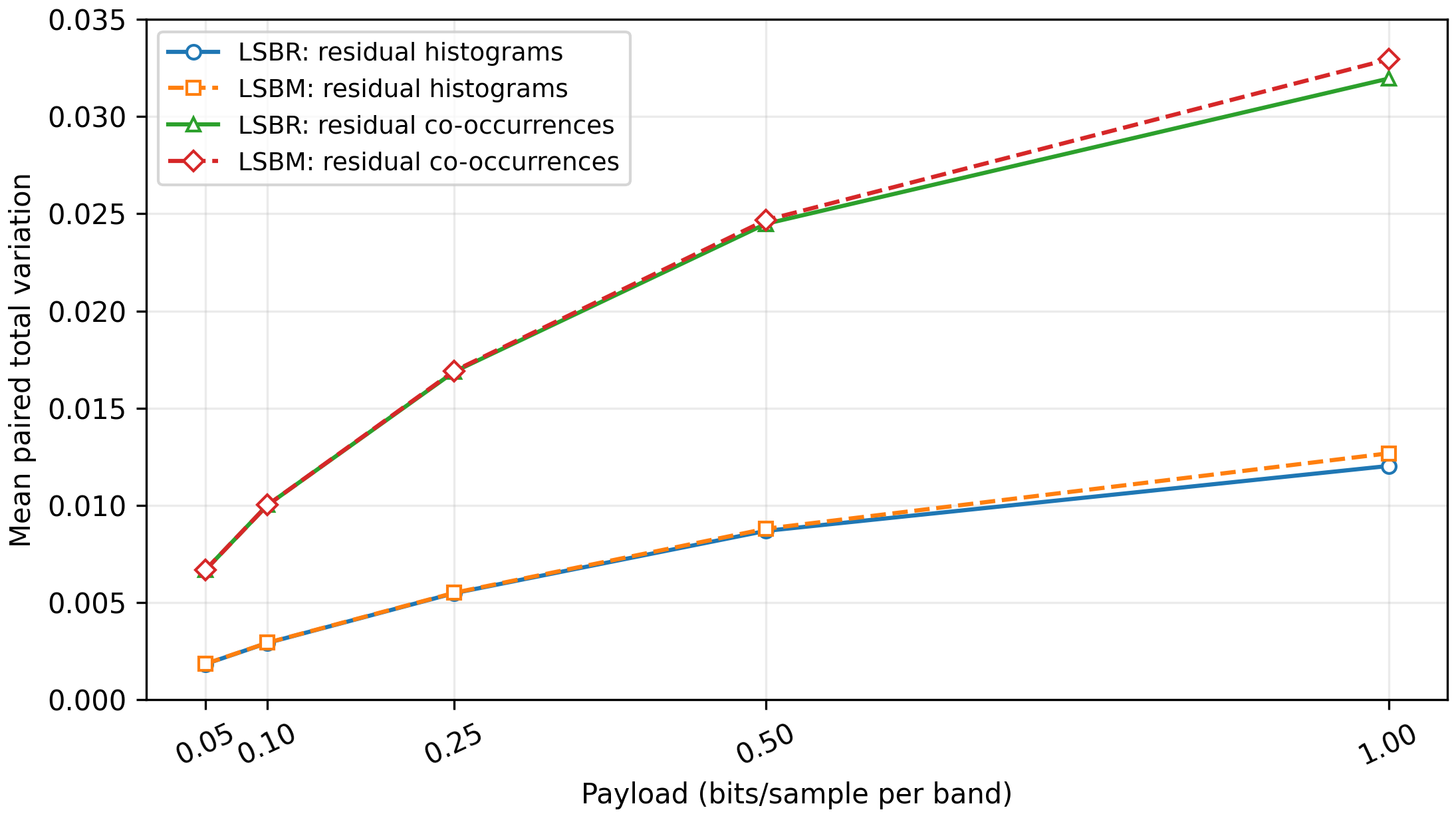}
\caption{Mean paired TV of residual histograms and residual co-occurrences ($T=7$) versus payload for LSBR and LSBM, development patches.}
\label{fig:restv}
\end{figure}

The paired comparisons require the original image. To address RQ1, descriptors computed from the image alone were examined, beginning with paired residual changes. Paired residual-histogram TV rose with payload (LSBR: 0.00184 at 0.05 and 0.01203 at 1.00 bits per sample); LSBM gave nearly identical values up to 0.50 (within 2\%) and 0.01268 at 1.00. Residual co-occurrences changed about three times more than residual histograms in TV terms (Figure~\ref{fig:restv}). By land cover (Table~\ref{tab:restv}), sea had the largest residual TV at all rates although it had the smallest DN-histogram TV, and urban had the smallest. The land-cover ordering is thus reversed relative to Table~\ref{tab:tv}: global and local histogram distances describe different effects of embedding, so the magnitude of DN-histogram distortion is not a measure of detectability.

\begin{table}[htbp]
\centering
\caption{Paired residual-histogram TV by land cover at $T=7$ for LSBR (five realisations averaged per cover).}
\label{tab:restv}
\small
\begin{tabular}{lcc}
\toprule
Category & Rate 0.10 & Rate 0.50 \\
\midrule
All (60) & 0.00293 & 0.00869 \\
Forest ($n=15$) & 0.002147 & 0.005186 \\
Sea ($n=25$) & 0.005207 & 0.016529 \\
Urban ($n=20$) & 0.000669 & 0.001522 \\
\bottomrule
\end{tabular}
\end{table}

\begin{figure}[htbp]
\centering
\includegraphics[width=0.66\textwidth]{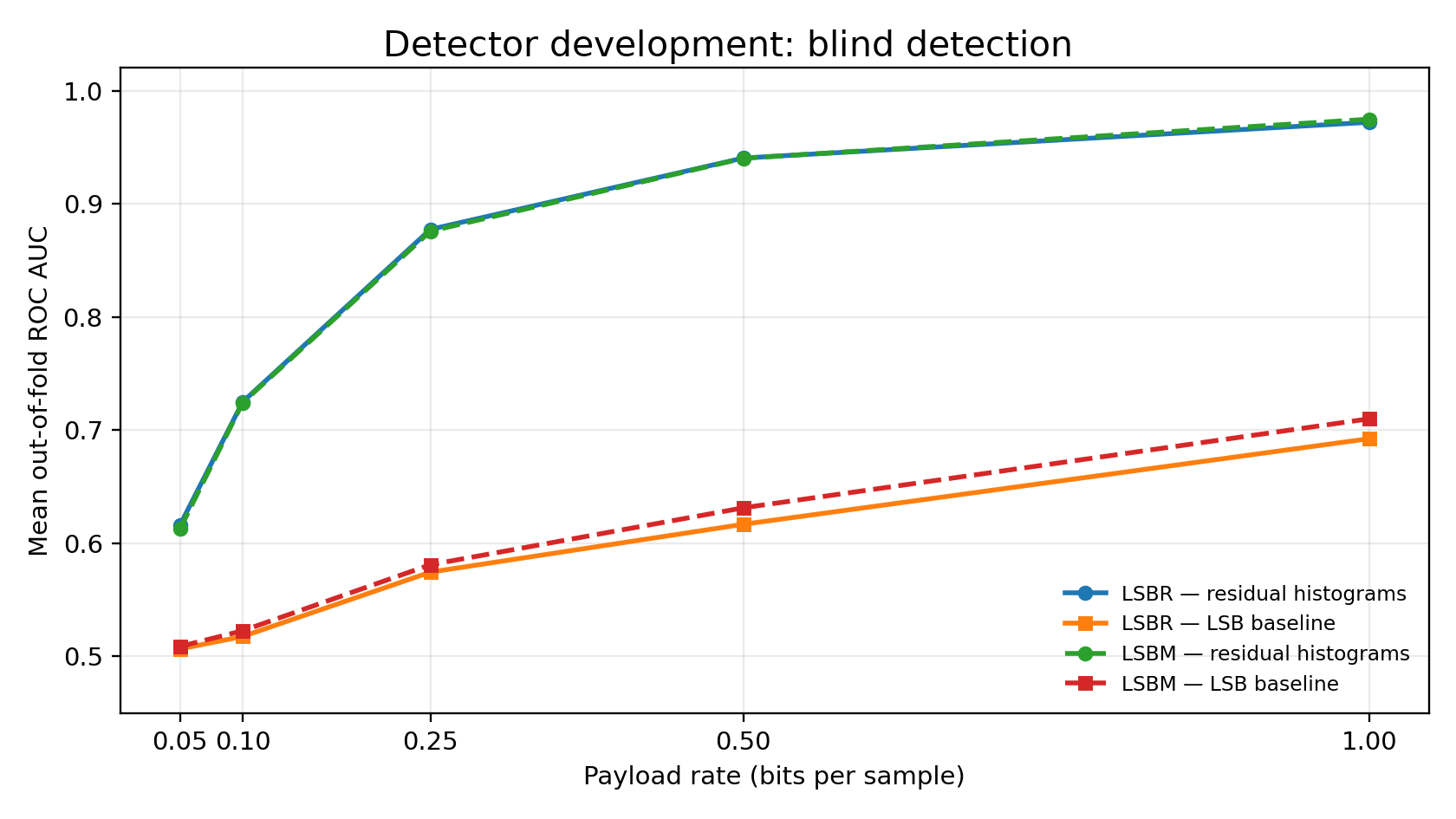}
\caption{Mean out-of-fold ROC-AUC of the residual-histogram features and the LSB/parity baseline versus payload, acquisition-grouped development validation.}
\label{fig:featauc}
\end{figure}

At 0.10 bits per sample the 240 residual histograms gave the highest acquisition-grouped AUC and were the most compact residual family (Table~\ref{tab:families}). Adding all other features did not raise AUC, and the parity and mutual-information features were close to chance. Across all payloads the residual-histogram detector remained well above the LSB/parity baseline (Figure~\ref{fig:featauc}). Mean pooled AUC at 0.10 bits per sample was 0.663 for $T=2$ (80 features), 0.702 for $T=4$ (144) and 0.725 for $T=7$ (240); mean per-acquisition AUC gave the same order (0.680, 0.700, 0.722), and $T=7$ was fixed before external scoring.

\begin{table}[htbp]
\centering
\caption{Mean out-of-fold AUC by feature family at 0.10 bits/sample and $T=7$.}
\label{tab:families}
\small
\begin{tabular}{lrcc}
\toprule
Feature family & Dimensions & LSBR AUC & LSBM AUC \\
\midrule
LSB/parity baseline & 28 & 0.518 & 0.523 \\
Spatial MI score & 16 & 0.511 & 0.511 \\
Residual co-occurrence & 3600 & 0.709 & 0.685 \\
All residuals & 3840 & 0.712 & 0.688 \\
Residuals + baseline + MI & 3884 & 0.703 & 0.685 \\
\textbf{Residual histograms} & \textbf{240} & \textbf{0.725} & \textbf{0.724} \\
\bottomrule
\end{tabular}
\end{table}

\subsection{Steganalysis Performance (RQ1, RQ2)}

\begin{figure}[htbp]
\centering
\includegraphics[width=0.55\textwidth]{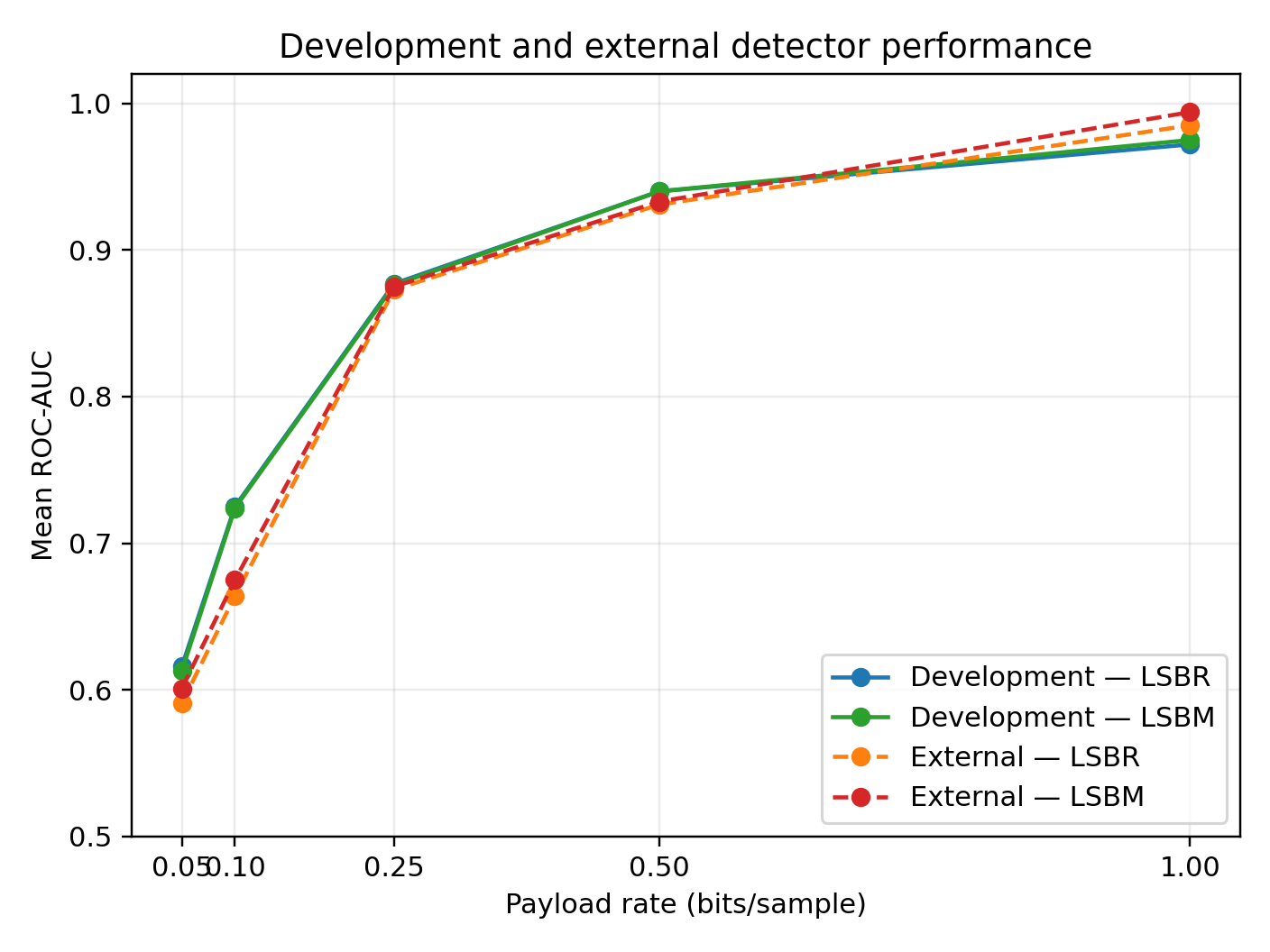}
\caption{Development out-of-fold AUC and frozen external AUC by method and payload, selected 240-feature configuration.}
\label{fig:devext}
\end{figure}

\paragraph{Payload and method.}
Table~\ref{tab:perf} gives development and external performance. In development, AUC rose from 0.613--0.616 at 0.05 bits per sample to 0.972--0.975 at 1.00. Both methods reached AUC 0.940 and balanced accuracy 0.858 at 0.50, with a development FPR of 0.190. LSBR and LSBM differed by at most 0.02 AUC at any rate. Externally, AUC rose from 0.591--0.601 to 0.985--0.994; at 0.50 it was within 0.01 of the development value, while at 0.10 it was 0.061 (LSBR) and 0.049 (LSBM) lower (Figure~\ref{fig:devext}).

\begin{table}[htbp]
\centering
\caption{Development (acquisition-grouped out-of-fold) and external (27 patches, nine sites, three dates) performance of the 240-feature detector; five-seed means; development AUC $\pm$ SD across seeds; external AUC and FPR with 95\% date-bootstrap intervals.}
\label{tab:perf}
\small
\setlength{\tabcolsep}{4pt}
\begin{tabular}{llccccccc}
\toprule
& & \multicolumn{2}{c}{Development} & \multicolumn{4}{c}{External} \\
\cmidrule(lr){3-4}\cmidrule(lr){5-8}
Method & Rate & AUC $\pm$ SD & BA & AUC [95\% CI] & BA & FPR [95\% CI] & TPR \\
\midrule
LSBR & 0.05 & $0.616\pm0.006$ & 0.573 & 0.591 [0.567, 0.721] & 0.541 & 0.267 [0.000, 0.800] & 0.348 \\
LSBR & 0.10 & $0.725\pm0.012$ & 0.630 & 0.664 [0.613, 0.810] & 0.581 & 0.237 [0.000, 0.711] & 0.400 \\
LSBR & 0.25 & $0.877\pm0.008$ & 0.775 & 0.873 [0.852, 0.927] & 0.741 & 0.126 [0.000, 0.378] & 0.607 \\
LSBR & 0.50 & $0.940\pm0.003$ & 0.858 & 0.931 [0.884, 0.998] & 0.867 & 0.111 [0.000, 0.333] & 0.844 \\
LSBR & 1.00 & $0.972\pm0.004$ & 0.925 & 0.985 [0.976, 1.000] & 0.933 & 0.111 [0.000, 0.333] & 0.978 \\
\midrule
LSBM & 0.05 & $0.613\pm0.013$ & 0.563 & 0.601 [0.579, 0.731] & 0.541 & 0.259 [0.000, 0.778] & 0.341 \\
LSBM & 0.10 & $0.724\pm0.010$ & 0.640 & 0.675 [0.620, 0.820] & 0.596 & 0.200 [0.000, 0.600] & 0.393 \\
LSBM & 0.25 & $0.876\pm0.006$ & 0.775 & 0.875 [0.856, 0.936] & 0.763 & 0.119 [0.000, 0.356] & 0.644 \\
LSBM & 0.50 & $0.940\pm0.006$ & 0.858 & 0.933 [0.894, 1.000] & 0.870 & 0.111 [0.000, 0.333] & 0.852 \\
LSBM & 1.00 & $0.975\pm0.003$ & 0.930 & 0.994 [0.991, 1.000] & 0.933 & 0.104 [0.000, 0.311] & 0.970 \\
\bottomrule
\end{tabular}
\end{table}

\begin{figure}[htbp]
\centering
\includegraphics[width=0.62\textwidth]{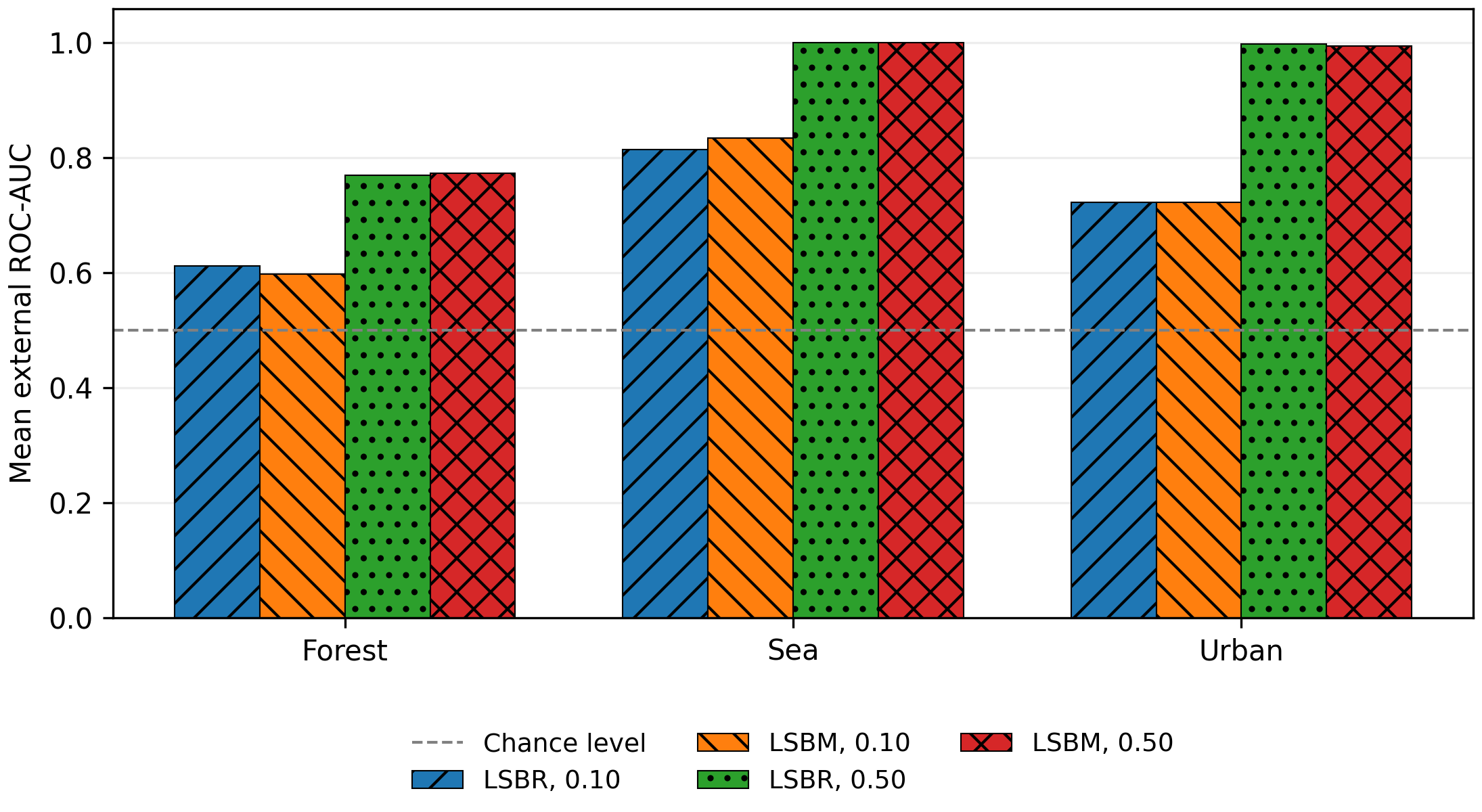}
\caption{Mean external ROC-AUC by land cover at 0.10 and 0.50 bits/sample (three sites per class, each observed on three dates; five-seed means).}
\label{fig:extlc}
\end{figure}

\paragraph{Land cover.}
Externally, detection depended on land cover (Figure~\ref{fig:extlc}). At 0.10 bits per sample sea had the highest AUC (0.815 LSBR, 0.835 LSBM) and forest the lowest (0.612, 0.598). At 0.50, sea reached AUC 1.000 with zero FPR in all seeds, urban reached 0.998 and 0.995 with zero FPR, and forest reached 0.770 and 0.773 with FPR 0.333.

\paragraph{Acquisition.}
In development, performance differed between held-out acquisitions (Table~\ref{tab:acq}). AUC was highest for 13 October (0.801 and 0.806; FPR 0.154 and 0.123), whereas the 1 September acquisition, with five covers, had FPR 1.000. Externally, false positives were concentrated in the 1 May acquisition (Table~\ref{tab:may}). At 0.10 bits per sample the May FPR was 0.711 (LSBR) and 0.600 (LSBM), and zero on 25 June and 28 September. All three May forest covers were flagged under every seed. At 0.50 the May forest FPR stayed at 1.000, which accounts for all false alarms at that rate.

\begin{table}[htbp]
\centering
\begin{minipage}[t]{0.52\textwidth}
\centering
\caption{Acquisition-held-out development results at 0.10 bits/sample.}
\label{tab:acq}
\small
\setlength{\tabcolsep}{3pt}
\begin{tabular}{lccccc}
\toprule
& & \multicolumn{2}{c}{AUC} & \multicolumn{2}{c}{FPR} \\
\cmidrule(lr){3-4}\cmidrule(lr){5-6}
Date & Covers & LSBR & LSBM & LSBR & LSBM \\
\midrule
29.07.2026 & 6 & 0.728 & 0.728 & 0.333 & 0.333 \\
17.08.2026 & 20 & 0.756 & 0.762 & 0.320 & 0.290 \\
24.08.2026 & 16 & 0.737 & 0.719 & 0.575 & 0.637 \\
01.09.2026 & 5 & 0.568 & 0.616 & 1.000 & 1.000 \\
13.10.2026 & 13 & 0.801 & 0.806 & 0.154 & 0.123 \\
\bottomrule
\end{tabular}
\end{minipage}\hfill
\begin{minipage}[t]{0.44\textwidth}
\centering
\caption{External false-positive rates in the 1 May 2026 acquisition (three covers per class).}
\label{tab:may}
\small
\setlength{\tabcolsep}{3pt}
\begin{tabular}{llcccc}
\toprule
Method & Rate & Forest & Sea & Urban & All \\
\midrule
LSBR & 0.10 & 1.000 & 0.800 & 0.333 & 0.711 \\
LSBR & 0.50 & 1.000 & 0.000 & 0.000 & 0.333 \\
LSBM & 0.10 & 1.000 & 0.467 & 0.333 & 0.600 \\
LSBM & 0.50 & 1.000 & 0.000 & 0.000 & 0.333 \\
\bottomrule
\end{tabular}
\end{minipage}
\end{table}

\subsection{External Transferability (RQ3)}
The 50 frozen classifiers produced 2,700 prediction records on the external tile with the 0.5 threshold unchanged. High ranking accuracy was retained (AUC 0.931 for LSBR and 0.933 for LSBM at 0.50 bits per sample), but the fixed-cutoff FPR was 0.111 for both methods, with a date-bootstrap interval of [0, 0.333]. Only three dates support this result, so the interval is descriptive.

Table~\ref{tab:pe} gives the minimum equal-prior error $P_E$ and the TPR at empirical FPR ceilings, computed retrospectively from the stored test scores. With 27 covers one false alarm equals 3.7\% FPR, so the 1\% and 5\% ceilings allow zero and one false alarm. At 0.50 bits per sample $P_E$ was 0.085, against a fixed-cutoff balanced error of about 0.13. At the 5\% ceiling the TPR was 0.437 (LSBR) and 0.459 (LSBM); at 1.00 bits per sample it was 0.859 and 0.941. Limiting false alarms therefore reduces detection substantially at intermediate payloads, and reliable fixed-threshold classification on new acquisitions is not established, even though discrimination remains high.

\begin{table}[htbp]
\centering
\caption{Minimum equal-prior error $P_E$ and maximum TPR under empirical FPR ceilings on the external set, five-seed means; thresholds chosen on the test scores for description only.}
\label{tab:pe}
\small
\begin{tabular}{llccc}
\toprule
Method & Rate & $P_E$ & TPR at FPR $\leq1\%$ & TPR at FPR $\leq5\%$ \\
\midrule
LSBR & 0.05 & 0.400 & 0.096 & 0.141 \\
LSBR & 0.10 & 0.348 & 0.207 & 0.259 \\
LSBR & 0.25 & 0.159 & 0.378 & 0.393 \\
LSBR & 0.50 & 0.085 & 0.437 & 0.437 \\
LSBR & 1.00 & 0.056 & 0.837 & 0.859 \\
\midrule
LSBM & 0.05 & 0.396 & 0.126 & 0.148 \\
LSBM & 0.10 & 0.344 & 0.170 & 0.200 \\
LSBM & 0.25 & 0.167 & 0.393 & 0.400 \\
LSBM & 0.50 & 0.085 & 0.437 & 0.459 \\
LSBM & 1.00 & 0.033 & 0.919 & 0.941 \\
\bottomrule
\end{tabular}
\end{table}

\section{Discussion}\label{sec:discussion}

\paragraph{Embedding and distortion.}
LSB embedding and extraction worked without errors on all 325 stego images, the modified fraction followed $r/2$, and histogram TV and DN entropy increased with payload. The even--odd pair imbalance predicted the B08 histogram TV for all three land covers. This agrees with Cachin's distinction between small numerical changes and statistical preservation~\cite{cachin1998}: a PSNR near 99\,dB coexists with clearly measurable distribution changes. The effect of embedding depends on the original distribution. Sea patches have relatively narrow DN distributions and the lowest entropy; their smaller DN-histogram change but larger residual change suggests that embedding disrupts local relationships more than the overall distribution. Smooth water surfaces may have more predictable differences between neighbours, making one-DN noise easier to distinguish, whereas the edges and texture of urban scenes may mask some residual changes. These are possible explanations, not measured causal effects.

\paragraph{Detection and comparison with published methods.}
The 240-feature residual histograms outperformed the parity baseline for both LSBR and LSBM, and the similar results for the two methods suggest that the detector responds to changes common to both rather than only to the replacement-specific parity pattern. Pevn\'y et al.\ reported minimum average detection errors of 2.7\% on CAMERA and 2.4\% on BOWS2 for LSB matching at 0.50 bits per pixel using 686 second-order SPAM features~\cite{pevny2010}. Fridrich and Kodovsk\'y reported median detection errors of 19.85\% at 0.10 and 7.85\% at 0.40 bits per pixel for optimally coded $\pm1$ embedding with a 12,753-feature rich model on BOSSbase~\cite{fridrich2012}. Here, the fixed-cutoff balanced error at 0.50 bits per sample was 14.2\% in development and about 13\% externally. These are not direct benchmarks: the published studies use photographic images and different sample sizes, embedding conditions and error protocols. The contribution here is a compact model tested on withheld satellite acquisitions, not improved performance over SPAM or rich models.

\paragraph{Land cover and transfer.}
At 0.50 bits per sample, external sea and urban AUCs were 1.000 and 0.995--0.998, while forest AUCs were 0.770--0.773. Urban patches nevertheless had the smallest paired residual TV in development. TV measures the size of a paired distribution change, whereas AUC measures the separation of classifier scores across covers and stegos, so small but consistent changes in informative bins can yield high AUC; the two quantities also come from different datasets. The May forest covers were flagged even without embedding. Natural variation in canopy structure, illumination or atmospheric correction could shift residual statistics, but the experiment cannot isolate these factors. The result is consistent with cover-source mismatch~\cite{lubenko2012,ker2014}: high ranking accuracy does not guarantee that a threshold learned on another source is appropriate. The retrospective 5\% FPR operating points gave detection rates below 46\% at 0.50 bits per sample, illustrating the cost of reducing false alarms.

\paragraph{Limitations.}
Detector development used 60 patches from five acquisitions and external evaluation used 27 observations of nine sites across three dates, so geographic, seasonal and acquisition effects cannot be assessed independently, and land cover cannot be fully separated from acquisition. Classifiers were trained for specified embedding methods, payloads and realisations, so detection under unknown or mixed conditions is unverified; adaptive, reversible and transform-domain embedding were not tested. RS analysis, sample-pair analysis, SPAM and rich models were not implemented under equivalent conditions. Pooled out-of-fold AUC combines scores from separately fitted models, and thresholds selected retrospectively on external scores are not validated operating points. The pair-imbalance and NDVI analyses use near-exact reconstructed covers and are therefore approximate. Finally, robustness to compression, resampling, reprojection and format conversion, and the preservation of radiometric accuracy and downstream products, were not assessed.

\section{Conclusions and Outlook}\label{sec:conclusion}

This paper measured the statistical effects of LSB embedding in Sentinel-2 Level-2A imagery and tested whether they could be detected without the original. \textbf{H1} is supported: mean DN-histogram TV increased from 0.0137 at 0.05 bits per sample to 0.1496 at 1.00, and DN entropy increased with payload. \textbf{H2} is supported descriptively: B08 showed strong DN-histogram changes in forest and urban patches, and sea had smaller DN-histogram changes but larger residual-histogram changes. For \textbf{RQ1}, the 240-feature residual detector distinguished cover from stego better than the parity and mutual-information baselines (development AUC 0.725 and 0.724 at 0.10 bits per sample). For \textbf{RQ2}, AUC increased with payload and was similar for both methods; sea and urban patches were easier to distinguish than forest, and false positives at 0.50 bits per sample occurred only in the May forest covers. For \textbf{RQ3}, external AUC at 0.50 bits per sample was 0.931 for LSBR and 0.933 for LSBM, but the frozen threshold gave an 11.1\% FPR. Ranking transferred; reliable threshold-based classification was not established.

The main contribution is a controlled framework linking embedding capacity, statistical distortion and detection in multispectral Earth observation imagery. Successful extraction and small DN changes do not establish undetectability or scientific data preservation; the study is a proof of concept on saved arrays, not a validated communication or operational detection system. Future work should use larger, independently sampled datasets with threshold calibration on data separate from development and testing; include adaptive and reversible embedding and unknown payloads; compare directly with RS, sample-pair, SPAM and rich-model detectors; and evaluate robustness on full tiles after common product-processing operations. Beyond detection, information hiding in Earth observation has been proposed for metadata resilience and error concealment~\cite{lee2007}, supplementary and secure data transmission~\cite{besdok2005,fan2022,liu2023,wibisono2020}, sensitive-target protection~\cite{chen2026}, and integrity, authentication and provenance~\cite{sharma2023,serraruiz2011,serraruiz2019,wang2025}. In all such applications, remote-sensing products are quantitative measurements, so visual imperceptibility is insufficient: the effects on radiometric accuracy, spectral relationships, derived indices and downstream analyses must be part of the evaluation.

\section*{Data Availability}
The source products are available from the Copernicus Data Space Ecosystem (\url{https://dataspace.copernicus.eu/}). Contains modified Copernicus Sentinel data (2026).


\end{document}